\documentclass[journal]{IEEEtran}

\ifCLASSINFOpdf
\else
   \usepackage[dvips]{graphicx}
\fi
\usepackage{url}

\usepackage{amsmath,amsfonts}
\usepackage{algorithmic}
\usepackage{algorithm}
\usepackage{array}
\usepackage[caption=false,font=normalsize,labelfont=sf,textfont=sf]{subfig}
\usepackage{textcomp}
\usepackage{stfloats}
\usepackage{url}
\usepackage{verbatim}
\usepackage{graphicx}
\usepackage{cite}
\usepackage{float}
\usepackage{subcaption}
\usepackage{xcolor}
\usepackage{amssymb}
\usepackage{bm}
\begin{document}
\title{Improved SOCP Relaxation for SRI-Unknown Emitter Localization Using a Moving Receiver}

\author{Sining Liu, Yaxing Yue, \IEEEmembership{Member, IEEE}, Jiayi Zhao, \IEEEmembership{Student member, IEEE}, Zhiguo Shi, \IEEEmembership{Fellow, IEEE}, Guisheng Liao, \IEEEmembership{Senior Member, IEEE}

\thanks{This work is supported in part by the National Natural Science Foundation of China under Grant 62431021, in part by the Fundamental Research Funds for the Central Universities, in part by the Innovation Fund of Xidian University, and in part by the Science and Technology Innovation Team of Shaanxi Province under Grant 2022TD-38. (Corresponding author: Guisheng Liao.)}

\thanks{The authors are with the National Key Laboratory of Radar Signal Processing, Xidian University, Xi’an 710071, China, and also with the College of Information Science and Electronic
 Engineering, Zhejiang University, Hangzhou 310027, China (e-mail: liusining@stu.xidian.edu.cn; yueyaxing@xidian.edu.cn; jyzhao@stu.xidian.edu.cn; shizg@zju.edu.cn; gsliao@xidian.edu.cn)}
}

\maketitle


\begin{abstract}
Employing a single moving receiver for emitter localization offers numerous advantages, including low cost, ease of implementation, and elimination of clock synchronization. A novel localization method is proposed for a stationary emitter with an unknown Signal Repetition Interval (SRI). We first construct a localization model based on time-of-arrival, taking into account potential missed detections, and then derive the Cramér-Rao Lower Bound. Given that the established model is non-convex, we reformulate the problem into a convex form and convert it to Second-order Cone Programming (SOCP) format. However, the SOCP formulation encounters convex hull issues, which may hinder far-field localization. To address this challenge, we introduce a penalty term to alleviate the convex hull problem for the first time. Simulation results demonstrate the effectiveness of the proposed approach in comparison to existing methods, and the validity of the penalty term is also confirmed.
\end{abstract}


\IEEEpeerreviewmaketitle

\section{Introduction}
\IEEEPARstart{E}{mitter} localization plays a vital role in wide applications, including sonar\cite{ref1}, radar\cite{ref2}, and wireless sensor networks\cite{ref3}. Commonly used localization information includes Angle of Arrival (AOA)\cite{add6}, Time of Arrival (TOA), and Time Difference of Arrival (TDOA)\cite{ref4,ref5,ref6}. AOA-based localization estimates the emitter's position using the signal's arrival angle, as determined by the antenna at each receiving node. However, many sensor elements are necessary, which will lead to high hardware costs\cite{add3,add2,add1}. TDOA, on the other hand, not only necessitates clock synchronization between spatially separated receivers but also requires at least three receivers to achieve two-dimensional localization\cite{ref8,ref9}. In contrast to multi-platform localization systems, single moving platform systems offer advantages such as fewer costs, faster deployment, and the elimination of inter-station communication and clock synchronization challenges\cite{ref10,ref11}.
\setlength{\belowcaptionskip}{-0.8cm}
\begin{figure}[!t]
\centering
{\includegraphics[width=2.5in]{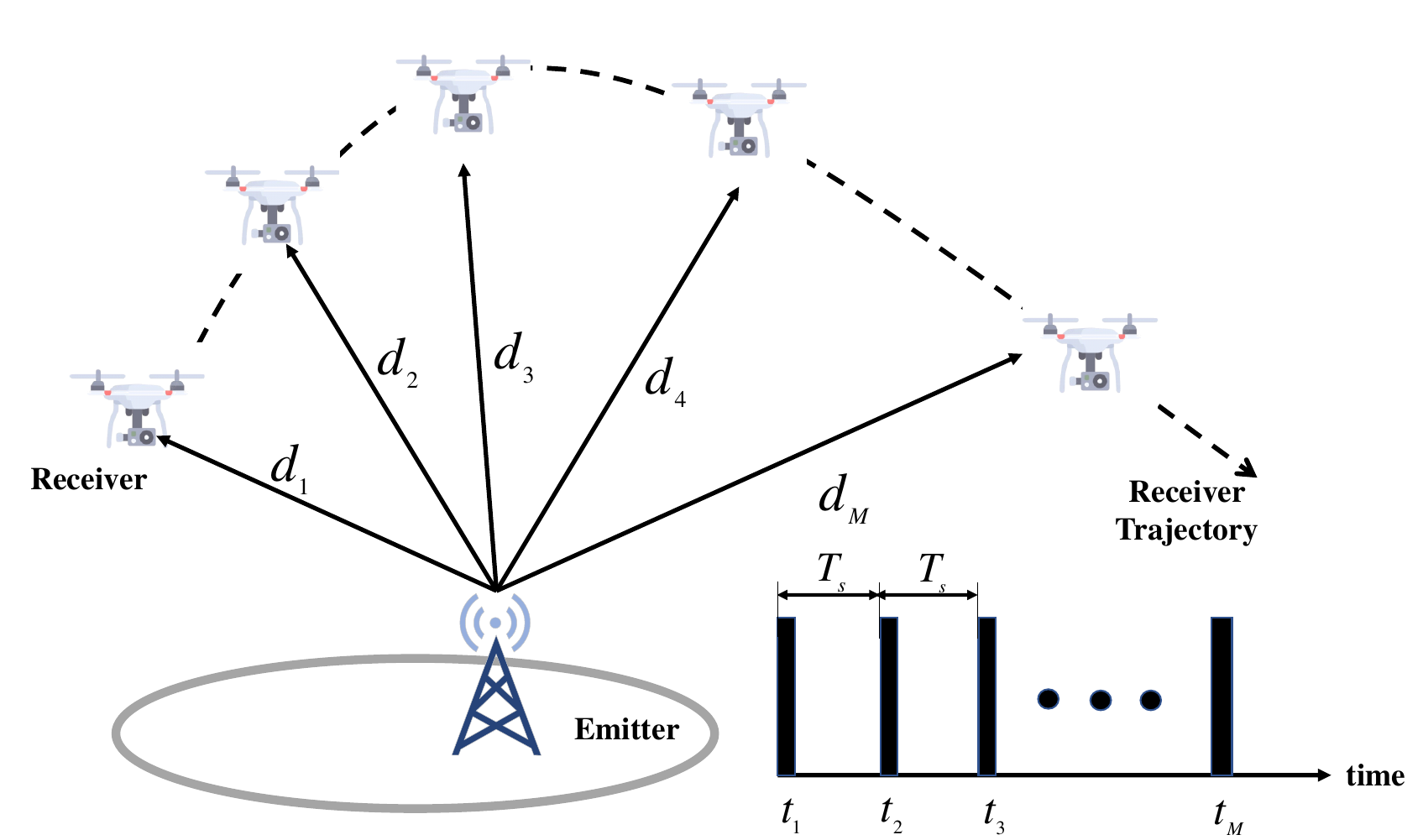}%
\caption{ Illustration of TOA measurement for stationary emitter using a moving receiver.}
\label{fig4}}
\end{figure}
For a single moving receiver, Doppler, AOA, and TOA measurements are usually utilized to locate the emitter. In \cite{ref12,ref13,add4}, extensive investigations have focused on the localization of a stationary emitter by means of AOA-only measurements, Doppler-only measurements, or the integration of AOA and Doppler measurements. Nevertheless, Doppler measurement requires that the receiver's motion direction is not perpendicular to the electromagnetic wave propagation direction. To avoid such problems, TOA-based localization methods using a single moving receiver have been studied in \cite{ref14, ref15, ref17, ref16}. Liu {\em et al.} \cite{ref14} have proposed an iterative Maximum Likelihood Estimation (MLE) method to estimate the location of SRI-unknown emitter, and account for missed signal detections. The iterative MLE method suffers from the problem of initial point selection. If its initial point is not properly chosen, the method will converge to a local optimal solution instead of a global optimal one. Zou {\em et al.} \cite{ref15} have proposed a semidefinite programming (SDP) method to jointly estimate the source location and Signal Repetition Interval (SRI) while analyzing the algorithm's robustness under uncertain receiver positions. But the SDP method faces excessive computational complexity when the number of intercepted TOAs is large. In addition, Zhang {\em et al.} \cite{ref16} have introduced a novel approach using the Second Difference of Time Delay (SDTD) and the Levenberg-Marquardt (LM) algorithm to solve the resulting nonlinear equations. This method may require discarding some TOA measurements, which could reduce the localization accuracy. The SDP method relaxes constraints to formulate convex problems. However, excessive relaxation may lead to the relaxed constraints failing to adequately approximate the original constraints. To address this, Qi {\em et al.} \cite{add5} employed the rank constrained semidefinite programming (RCSDP) method to relax the original constraints and introduced a penalty term. This penalty term alleviates the convex hull issue, allowing the relaxed constraints to more closely approximate the original constraints.
\\
\indent To resolve iterative algorithm initialization and signal pulse missing issues, we construct a single receiver localization model based on TOA measurements, considering the case of missed detections. Then, we relax the initial non-convex localization model and reformulate it into the Second-Order Cone Programming (SOCP) form. Furthermore, a novel penalty term is introduced to mitigate algorithmic failures in far-field localization scenarios. Simulation results under both near-field and far-field conditions demonstrate that the localization accuracy closely approaches the Cramér-Rao Lower Bound (CRLB). We compare several current localization methods, and the experiment show that the proposed algorithm achieves better localization accuracy. The optimal range for selecting penalty factors is also presented via simulations, ensuring the algorithm's effectiveness.

\vspace{-2pt}
\section{Localization model and crlb}
\subsection{Localization Model and Problem Formulation}
Consider a two-dimensional localization scenario where a stationary emitter is located at an unknown position $\mathbf{u}=[x_{_t},y_{_t}]^\mathrm{T}$, where $(.)^\mathrm{T}$ denotes the transpose operator. The emitter transmits pulse signals with a period of $T_{s}$, which is intercepted by a moving receiver. During the observation interval, the emitter transmits a total of $M$ pulse signals. Signal reception may fail due to antenna rotation and high noise levels. Based on the above setup, the TOA of the $j$-th received signal can be expressed as
\vspace{3pt}
\begin{equation}\label{equ1}
    t_j=t_0+\frac{\left\|\mathbf{u}-\mathbf{s}_j\right\|}c+N_jT_s+e_j,j=1,2,...,M ,
\end{equation}
where $t_0$ represents the initial transmission time of the signal, $c$ denotes the speed of electromagnetic wave. $\mathbf{s}_j$ represents the position of the receiving station, $\frac{\left\|\mathbf{u}-\mathbf{s}_j\right\|}c$ denotes the signal propagation time, and $\left\|{\boldsymbol{.}}\right\|$ is the Euclidean distance, also known as the $L_2$-norm. $e_j$ represents the error in the TOA during the interception process, which follows a zero-mean Gaussian distribution with variance $\sigma_t^2$. It is assumed that the TOA measurement errors at different time are statistically independent. Fig.~\ref{fig4} illustrates a single moving receiver localization scenario using TOA.

In \eqref{equ1}, $N_{j}$ is a positive integer, and it is assumed that $N_j>N_i\text{,}i<j$. The term $t_0+N_jT_s$ represents the time at which the emitter transmits the $j$-th signal. However, due to miss detection of some signal pulses, $N_{j}$ does not satisfy $N_j=N_{j-1}+1$. In certain situations, $N_j-N_{j-1}$ might be very large. For instance, if the receiver's antenna rotates or the emitter temporarily stops transmitting signals, the receiver may fail to capture all the pulses, which might introduce ambiguity in the estimation of signal period. Under such conditions, $N_jT_s$ can be expressed as $(N_j/N)\cdot(NT_s)$, where $N$ is the greatest common divisor of $N_j$. This ambiguity neither affects the performance of the SOCP algorithm nor compromises the validity of the signal model described in \eqref{equ1}\cite{ref14}.

By multiplying both sides of \eqref{equ1} by $c$, we obtain
\vspace{3pt}
\begin{equation}\label{equ2}
    r_j=t_0c+N_jT_sc+\parallel\mathbf{u}-\mathbf{s}_j\parallel+n_j,j=1,2,...,M ,
\end{equation}
where $r_j$ represents the pseudo-range measurement, and the error distribution becomes a zero-mean Gaussian distribution with a variance of $c^2\mathbf{\sigma}_t^2$. Based on \eqref{equ2}, the maximum likelihood estimation (MLE) can be expressed as
\begin{equation}\label{equ3}
    \min_{\mathbf{u},t_0,T_s}\sum_{j=1}^M\frac{\left(r_j-\parallel\mathbf{u}-\mathbf{s}_j\parallel-t_0c-N_jT_sc\right)^2}{c^2\mathbf{\sigma}_j^2} ,
\end{equation}
where $\mathbf{u}$ and $t_0$ are unknown, and the signal period $T_s$ can be estimated using existing Modified Euclidean Algorithm (MEA) \cite{ref24} or  the integer
Lattice Line Search (ZnLLS) method\cite{ref25}, since $T_s$ can be reliably estimated through these two methods, it is therefore treated as a known quantity in our analysis. Equation \eqref{equ3} is nonlinear and non-convex, making the MLE challenging to solve.
\subsection{\text{Cramér}-Rao Lower Bounds}
According to \eqref{equ3}, the emitter's position $\mathbf{u}$ and the signal transmission start time $t_0$ are unknown. In order to obtain the CRLB of the TOA measurement model, we define an unknown parameter vector ${\boldsymbol{\hat\theta}}=[\mathbf{u}^\mathrm{T},t_0,T_s]^\mathrm{T}$. Then, the calculation of the Fisher Information Matrix (FIM) proceeds as follows\cite{ref26}
\begin{equation}\label{equ4}
    \mathbf{I}(\boldsymbol{\hat\theta})=\mathbf{H}(\boldsymbol{\hat\theta})^\mathrm{T}\mathbf{Q^{-1}H}(\boldsymbol{\hat\theta}),
\end{equation}
where $\mathbf{Q}=c^2\mathrm{diag}([\sigma_1^{2},\sigma_2^{2},...,\sigma_M^{2}])$, $\mathrm{diag}(.)$ represents a diagonal matrix, and 
\begin{equation}\label{equ5}
    \mathbf{H}(\boldsymbol{\hat\theta})=\begin{bmatrix}\frac{x-x_1}{\|\mathbf{u}-\mathbf{s}_1\|}&\frac{y-y_1}{\|\mathbf{u}-\mathbf{s}_1\|}&c&N_1c\\\frac{x-x_2}{\|\mathbf{u}-\mathbf{s}_2\|}&\frac{y-y_2}{\|\mathbf{u}-\mathbf{s}_2\|}&c&N_2c\\\vdots&\vdots&\vdots&\vdots\\\frac{x-x_M}{\|\mathbf{u}-\mathbf{s}_M\|}&\frac{y-y_M}{\|\mathbf{u}-\mathbf{s}_M\|}&c&N_Mc\end{bmatrix} .
\end{equation}
\indent The CRLB of the position of the emitter $\mathbf{u}$ can be calculated as follows
\begin{equation}\label{equ6}
    Var(\mathbf{u})\geq\left[\mathbf{I}^{-1}(\boldsymbol{\hat\theta})\right]_{1,1}+\left[\mathbf{I}^{-1}(\boldsymbol{\hat\theta})\right]_{2,2}
\end{equation}
\section{Localization algorithm}
Based on the problem illustrated in \eqref{equ3}, the SOCP relaxation method will be used to address the issue mentioned above. Subsequently, \eqref{equ3} can be expressed in a matrix-vector form as follows
\begin{equation}\label{equ7}
    \begin{gathered}
        \min_{\mathbf{u},\mathbf{d},t_0} \quad (\mathbf{r}-\mathbf{d}-t_0c\mathbf{1}_M-T_sc\mathbf{q})^\mathrm{T}\mathbf{Q}(\mathbf{r}-\mathbf{d}-t_0c\mathbf{1}_M-T_sc\mathbf{q}) \\      
        \text{s.t.} \quad d_j = \left\|\mathbf{u} - \mathbf{s}_j\right\|, \quad j = 1, 2, \ldots, M ,
    \end{gathered}
\end{equation}
where $\mathbf{d}=[d_1,d_2,\ldots,d_M]^\mathrm{T},\mathbf{r}=[r_1,r_2,\ldots,r_M]^\mathrm{T}$, $\mathbf{q}=[N_1,N_2,\ldots,N_M]^\mathrm{T}$, $\mathbf{h}=\begin{bmatrix}t_0,T_s\end{bmatrix}^\mathrm{T}$, and $\mathbf{F}=\begin{bmatrix}\mathbf{1}_M,\mathbf{q}\end{bmatrix}$, $\mathbf{1}_M$ is the column vector of $M$ ones. Therefore, {(}\ref{equ7}{)} can be expressed as
\begin{equation}\label{equ8}
    \begin{gathered}
         \min_{\mathbf{u},\mathbf{d},t_0}(\mathbf{r}-\mathbf{d}-c\mathbf{F}\mathbf{h})^\mathrm{T}\mathbf{Q}(\mathbf{r}-\mathbf{d}-c\mathbf{F}\mathbf{h})\\s.t.\quad d_j=\parallel\mathbf{u}-\mathbf{s}_j\parallel,j=1,2,\ldots,M .
    \end{gathered} 
\end{equation}
\indent The problem in \eqref{equ1} is thus reformulated as a quadratic programming problem. However, due to the nonlinear constraints, the problem is inherently non-convex. To address this issue, the equality constraint in \eqref{equ8} is relaxed to an inequality constraint and a penalty term $\mathbf{\delta d}^\mathrm{T}\mathbf{d}$ is incorporated to encourage compliance with the relaxed constraint. Consequently, the original non-convex problem is transformed into the following convex optimization problem
\begin{equation}\label{equ9}
    \begin{gathered}
    \min_{\mathbf{u},\mathbf{d},t_0}(\mathbf{r}-\mathbf{d}-c\mathbf{F}\mathbf{h})^\mathrm{T}\mathbf{Q}(\mathbf{r}-\mathbf{d}-c\mathbf{F}\mathbf{h})+\delta\mathbf{d}^\mathrm{T}\mathbf{d}\\s.t.\quad d_j\geq\parallel\mathbf{u}-\mathbf{s}_j\parallel,j=1,2,...,M .
    \end{gathered}
\end{equation}
\indent In \eqref{equ9}, $\delta$ is a small positive penalty factor that enforces the relaxed constraint to closely approximate the original equality constraint. In the absence of penalty term, the variable $\mathbf{d}$ can assume arbitrary values. However, excessively large values in $\mathbf{d}$ may lead to a mismatch between the convex solution and the true location, causing SOCP to fail in estimating the position accurately. The penalty term prevents this by increasing the objective function value as elements in $\mathbf{d}$ grow, penalizing and discarding such solutions, ensuring reliable localization.\\
\indent In addition, using the localization model in \eqref{equ9} may cause failure in far-field localization due to the convex hull problem inherent in \eqref{equ9} \cite {ref20}. In SOCP localization, the relaxed constraints are not exactly equivalent to the original ones, which limits the search area to the convex hull of the receiver positions. If the emitter lies within the convex hull, corresponding to near-field conditions, the algorithm operates effectively. Conversely, when the emitter lies outside the convex hull, \eqref{equ9} cannot reliably estimate the emitter’s position. To mitigate such limitation, the relaxed constraints in \eqref{equ9} must closely match the original ones. Here, we try to propose an additional penalty term to restrict the inequality relaxation.\\
\indent When constructing the penalty term, two factors should be considered. At first, the penalty term must maintain the convexity
property. Then, the penalty term should be simple to transform into SOCP form. Thus the penalty term is designed as
\vspace{-8pt}
\begin{equation}
  \begin{gathered}
   \phi =\sum_{j=2}^M\left\{\frac{1}{2}[\left(c\tau_{j1}+d_1\right)^2-d_j^2]\right\}^2,
    \end{gathered}
    \vspace{-8pt}
\end{equation}
where $\tau_{j1}=t_j-t_1-(N_j-N_1)T_s$. The penalty factor constructed in this way can approximate the original constraint as closely as possible. Its expanded form in matrix notation is given as follows
\begin{equation}\label{equ10}
  \begin{gathered}
     \phi = \left\|(\mathbf{H}\boldsymbol{\mu}-\mathbf{b})\right\|^2\\
    \mathbf{H}=\begin{bmatrix}\mathbf{s}_2^\mathrm{T}-\mathbf{s}_1^\mathrm{T}&c\tau_{21}\\\vdots&\vdots\\\mathbf{s}_M^\mathrm{T}-\mathbf{s}_1^\mathrm{T}&c\tau_{M1}\end{bmatrix}\boldsymbol{\in}\mathbb{R}^{(M-1)\times3} \\
    \boldsymbol{\mu}=\begin{bmatrix}\mathbf{u}^T&d_1\end{bmatrix}^\mathrm{T}\in\mathbb{R}^{3\times 1}\\
    \mathbf{b}=\frac{1}{2}\begin{bmatrix}\mathbf{s}_2^\mathrm{T}\mathbf{s}_2-\mathbf{s}_1^\mathrm{T}\mathbf{s}_1-\left(c\tau_{21}\right)^2\\\vdots\\\mathbf{s}_M^\mathrm{T}\mathbf{s}_M-\mathbf{s}_1^\mathrm{T}\mathbf{s}_1-\left(c\tau_{M1}\right)^2\end{bmatrix}\in\mathbb{R}^{(M-1)\times1}.
  \end{gathered}
\end{equation}
\indent Since $\tau_{j1}$ contains the unknown variable $N_j-N_1$, construction of the penalty term becomes challenging. However, by ignoring the distance information $d_{j}$ and the error $e_j$ in \eqref{equ1}, the difference between the TOA of the $j$-th signal and the TOA of the first signal can be obtained as follows\cite{ref14}
\begin{equation}\label{equ11}
    N_j-N_1=\mathrm{round}(\frac{t_j-t_1}{T_s}),
\end{equation}
where $\mathrm{round}(a)$ returns the integer closest to $a$, and in general $N_1=0$. Since $T_s$ has been obtained by MEA or ZnLLS, $N_j-N_1$ can then be obtained. Incorporating \eqref{equ10} into the penalty term of \eqref{equ9} results in the modified localization model as follows
\begin{equation}\label{equ12}
    \begin{gathered}   \min_{\mathbf{u},\mathbf{d},t_0}(\mathbf{r}-\mathbf{d}-c\mathbf{F}\mathbf{h})^\mathrm{T}\mathbf{Q}(\mathbf{r}-\mathbf{d}-c\mathbf{F}\mathbf{h})+\\
        \delta\left(\mathbf{d}^\mathrm{T}\mathbf{d}+\left\|(\mathbf{H}\boldsymbol{\mu}-\mathbf{b})\right\|^2\right)\\s.t.\quad d_j\geq\parallel\mathbf{u}-\mathbf{s}_j\parallel,j=1,2,...,M.
    \end{gathered}
\end{equation}
\indent The noise covariance matrix $\mathbf{Q}$ is a symmetric positive definite matrix, thus a Cholesky decomposition can be performed to obtain $\mathbf{Q}=\mathbf{R}^\mathrm{T}\mathbf{R}$. Then, \eqref{equ12} can be transformed into the following SOCP form
\begin{equation}\label{equ13}
    \begin{gathered}   \min_{\mathbf{u},\mathbf{d},t_0}\mathbf{1}_3^\mathrm{T}\boldsymbol{\eta} \\
    s.t.\quad\alpha\geq||\mathbf{R}(\mathbf{r-d-}c\mathbf{Fh})|| \\
     \beta\geq||\sqrt{\delta}\mathbf{d}\| \\
    \gamma\geq||\sqrt{\delta}(\mathbf{H}\boldsymbol{\mu}-\mathbf{b})|| \\
    d_j\geq\parallel\mathbf{u}-\mathbf{s}_j\parallel,j=1,2,...,M,
    \end{gathered}
\end{equation}
where $\boldsymbol{\eta}=\begin{bmatrix}\alpha,\beta,\gamma\end{bmatrix}^\mathrm{T}$. To reformulate \eqref{equ13} into the standard SOCP form, a new optimization variable $\boldsymbol{\psi}=\begin{bmatrix}\boldsymbol{\eta}^\mathrm{T},\mathbf{u}^\mathrm{T},\mathbf{d}^\mathrm{T}\end{bmatrix}^\mathrm{T}\in\mathbb{R}^{(M+5)\times1}$ is introduced, along with a coefficient vector $\boldsymbol{\nu}=\begin{bmatrix}\mathbf{1}_3^\mathrm{T},\mathbf{O}_{1\times(M+2)}\end{bmatrix}^\mathrm{T}\in\mathbb{R}^{(M+5)\times1}$. Let $\boldsymbol{\epsilon}_p^q\in\mathbb{R}^{p\times1}$ be a vector with the $q$-th element equal to 1 and all other elements equal to $0$, and $\mathbf{O}_{m \times n}$ be an $m \times n$ zero matrix. The standard $k$-dimensional second-order cone is defined as follows
\begin{equation}\label{equ15}
    \mathrm{cone^k}=\left\{\begin{bmatrix}\boldsymbol{\omega}\\\rho\end{bmatrix}|\rho\in\mathbb{R},\boldsymbol{\omega}\in\mathbb{R}^{k-1},\parallel\boldsymbol{\omega}\parallel\leq\rho\right\} .
\end{equation}
\indent The original localization problem model can be transformed into the following SOCP form
\begin{equation}
    \begin{gathered}
    \min_{\mathbf{u},\mathbf{d},t_0} \boldsymbol{\nu}^\mathrm{T} \boldsymbol{\psi} \\
    \text{s.t.}\
    \begin{bmatrix}
        \mathbf{O}_{M \times 5} & -\mathbf{R} \\
        1 & \mathbf{O}_{1 \times (M+4)}
    \end{bmatrix} \boldsymbol{\psi}
    + \begin{bmatrix}
        \boldsymbol{R} \Big(\mathbf{r} - c \mathbf{F} \mathbf{h} \Big) \\
        0
    \end{bmatrix} \in \mathrm{cone^{M+1}} \\
    \begin{bmatrix}
        \mathbf{O}_{M \times 5} & \sqrt{\delta} \mathbf{I}_{M \times M} \\
        \left(\boldsymbol{\epsilon}_5^2\right)^T & \mathbf{O}_{1 \times M}
    \end{bmatrix} \boldsymbol{\psi} \in \mathrm{cone^{M+1}} \\
    \begin{bmatrix}
        \mathbf{O}_{(M-1) \times 3} & \sqrt{\delta}\mathbf{H} & \mathbf{O}_{(M-1) \times (M-1)} \\
        & \left(\boldsymbol{\epsilon}_3^3\right)^T & \mathbf{O}_{1 \times (M+2)}
    \end{bmatrix} \boldsymbol{\psi}
    + \begin{bmatrix}
        -\sqrt{\delta}\mathbf{b} \\
        0
    \end{bmatrix} \in \mathrm{cone^M} \\
    \begin{bmatrix}
       \mathbf{O}_{2 \times 3} & \mathbf{I}_{2 \times 2} & \mathbf{O}_{2 \times M} \\
        \mathbf{O}_{1 \times 3} & \mathbf{O}_{1 \times 2} & (\boldsymbol{\epsilon}_M^j)^T
    \end{bmatrix} \boldsymbol{\psi}
    + \begin{bmatrix}
        -\mathbf{s}_j \\
        0
    \end{bmatrix} \in \mathrm{cone^3},
    j = 1, 2, \cdots, M .
    \end{gathered}
\end{equation}
\indent The mathematical model represented in \eqref{equ12} has been successfully transformed into its corresponding SOCP form. By applying the interior-point algorithm, the global optimal solution can be obtained, which provides the estimated location of the emitter.
\vspace{-10pt}
\section{Simulation results}
\setlength{\belowcaptionskip}{-0.5cm}
\begin{figure*}[]
\centering
\subfloat[]{\includegraphics[width=2.3in,height=1.7in]{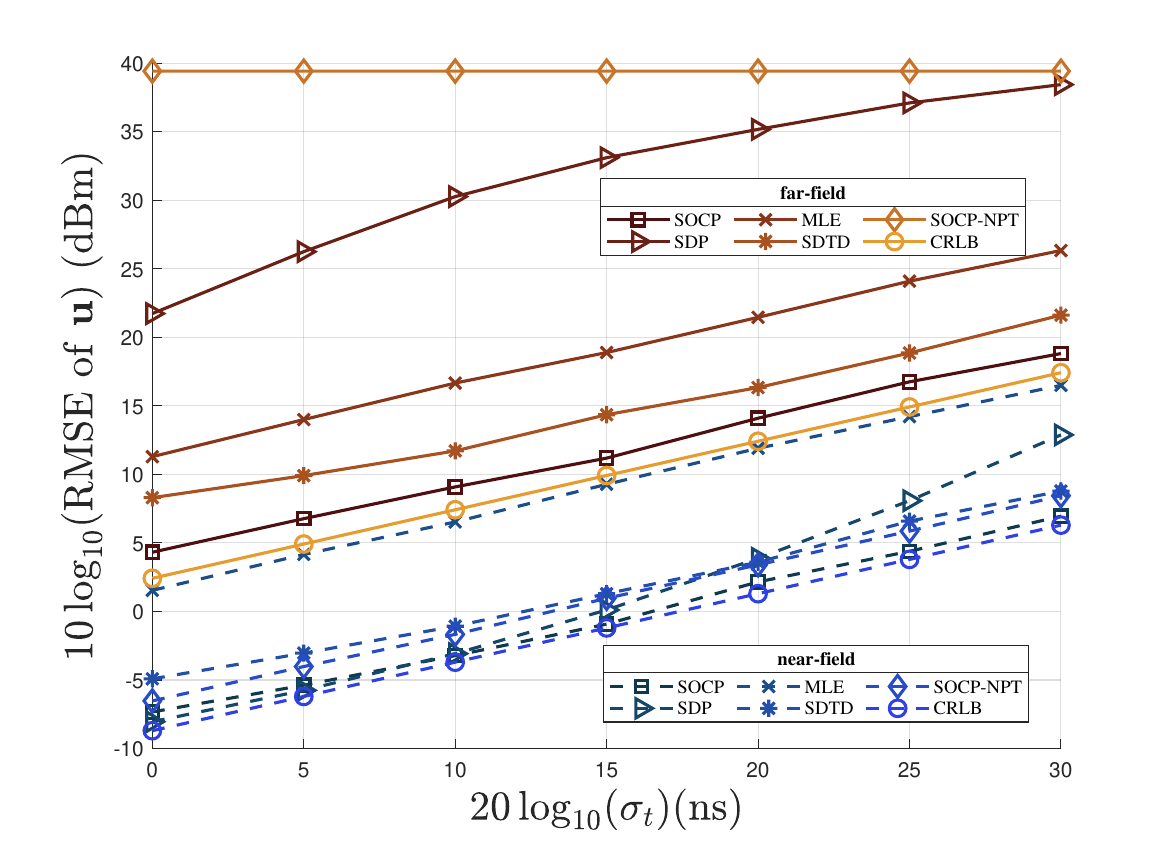}}%
\label{fig2_a}
\hfil
\subfloat[]{\includegraphics[width=2.3in,height=1.7in]{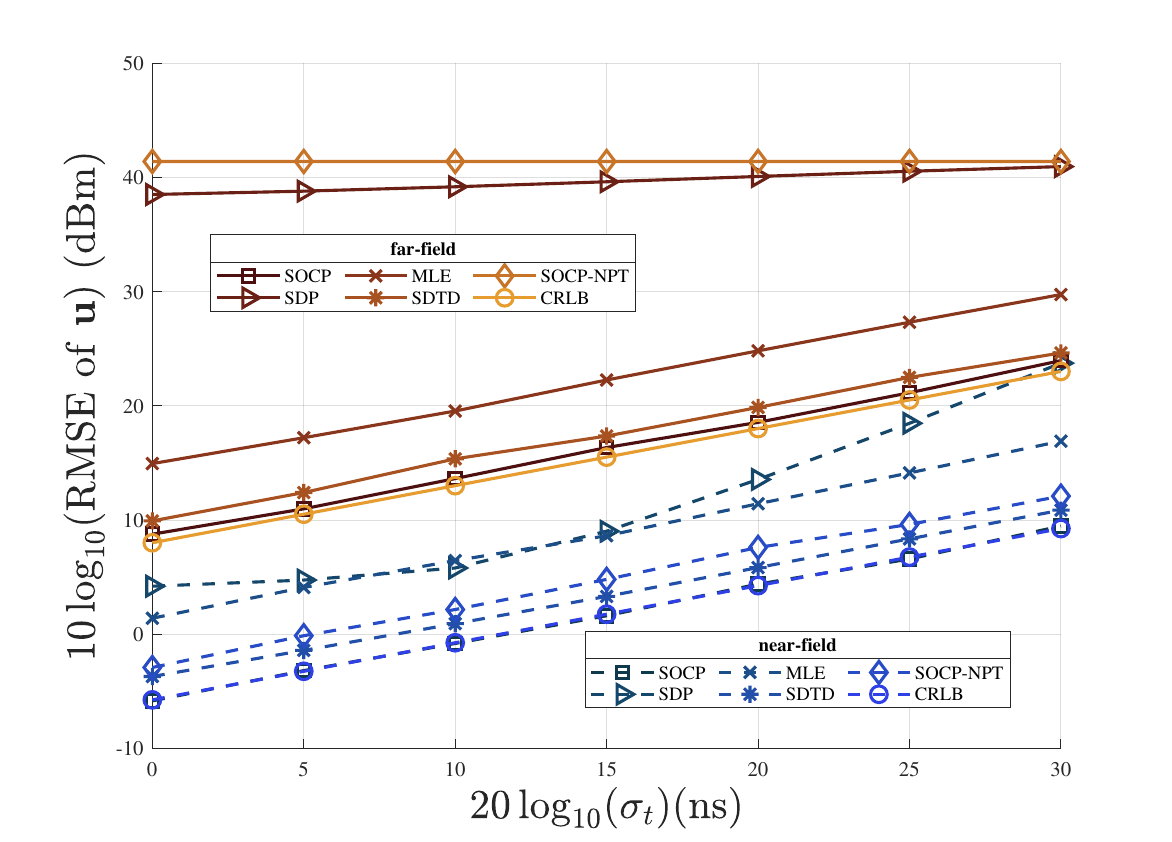}}%
\label{fig2_b}
\hfil
\subfloat[]{\includegraphics[width=2.3in,height=1.7in]{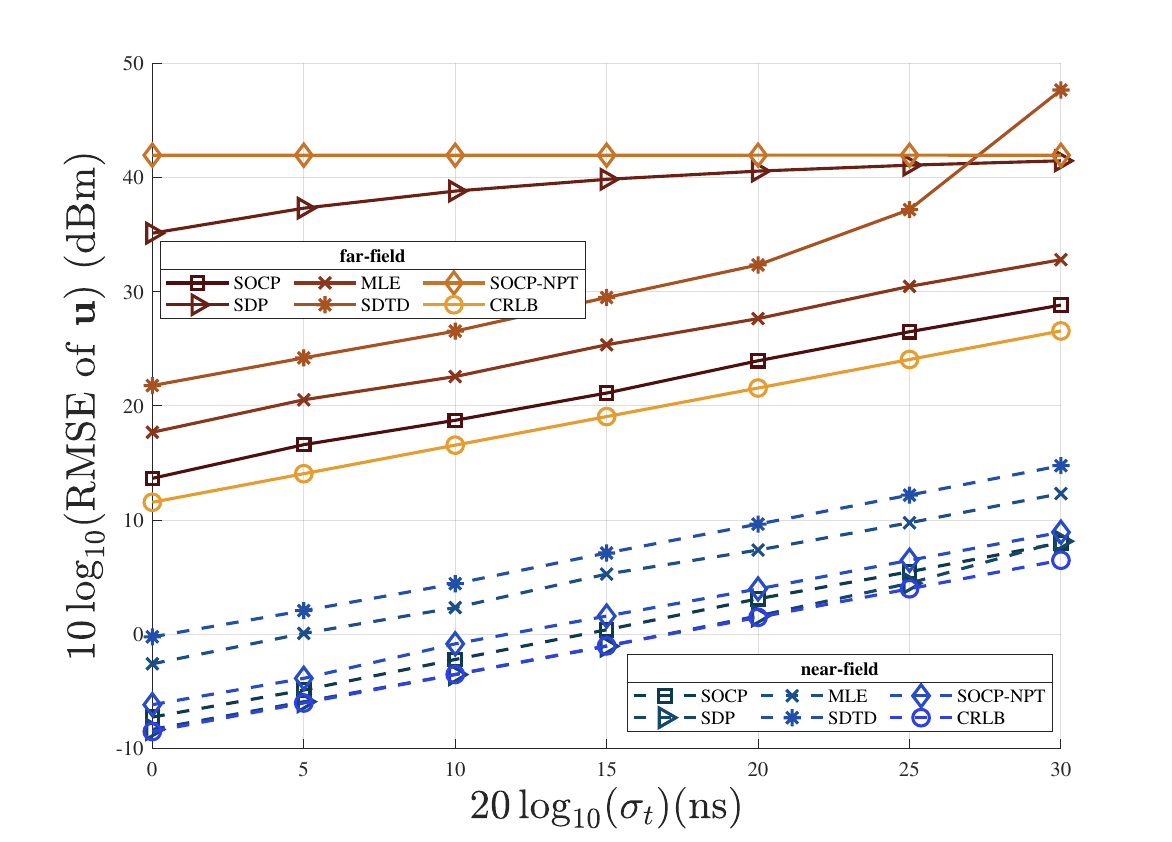}}%
\label{fig2_b}
\hfil
\subfloat[]{\includegraphics[width=2.2in]{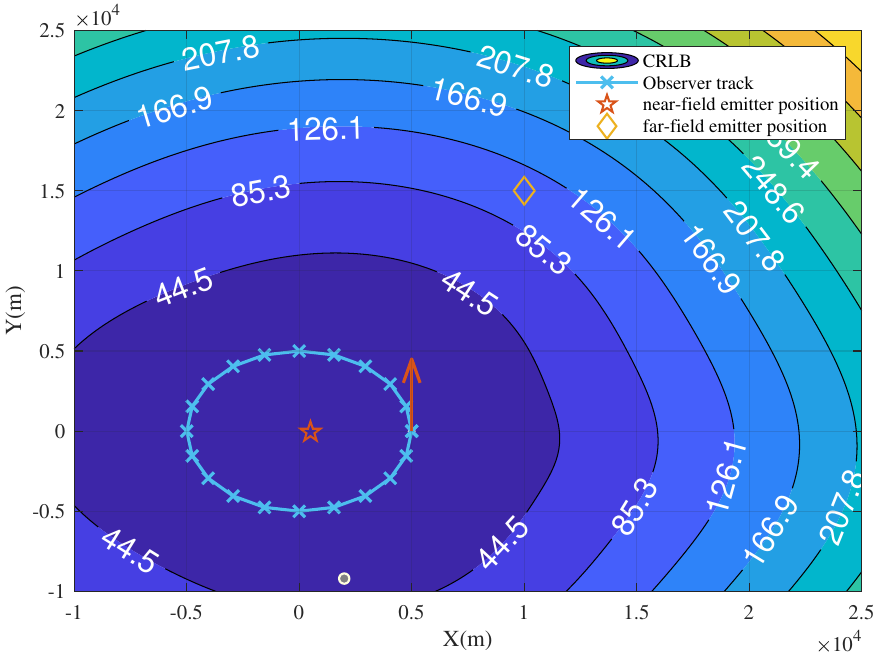}}%
\label{fig2_b}
\hfil
\subfloat[]{\includegraphics[width=2.2in]{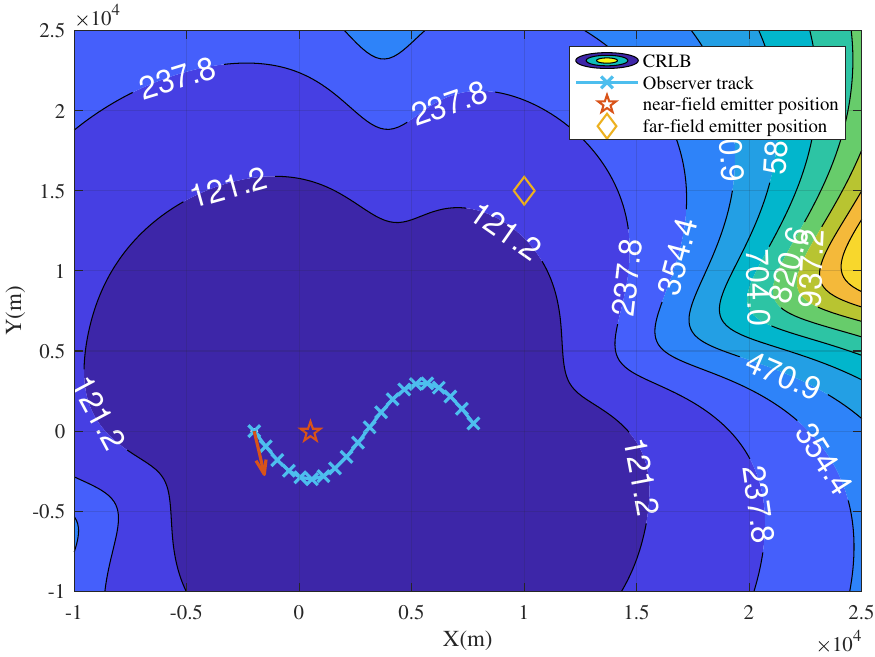}}%
\label{fig2_b}
\hfil
\subfloat[]{\includegraphics[width=2.2in]{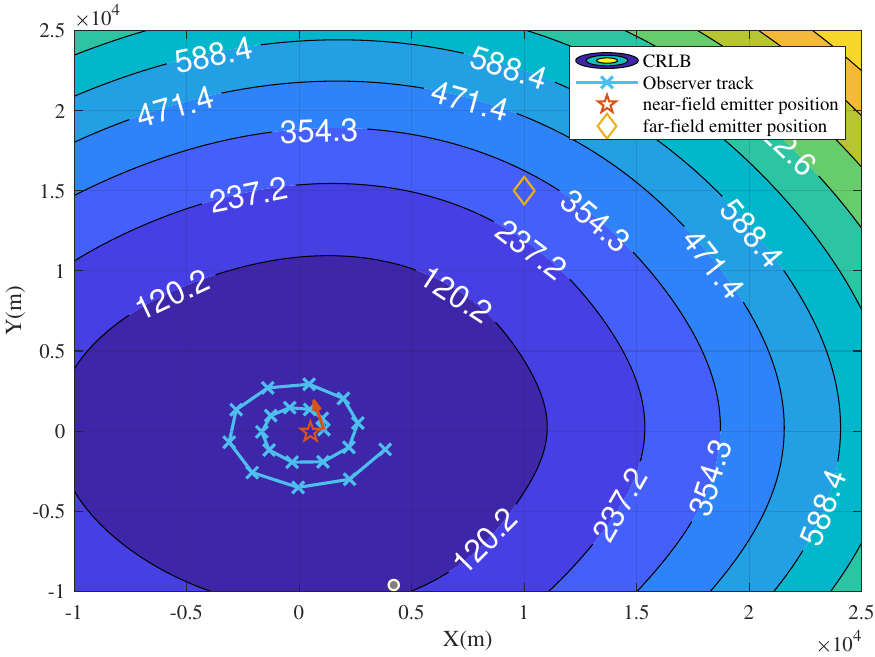}}%
\label{fig2_b}
\caption{The RMSE of each algorithm for different localization scenarios, penalty factor $\delta=10^{-5}$. (a) RMSE comparisons for circular trajectory. (b) RMSE comparisons for S-shaped trajectory. (c) RMSE comparisons for spiral trajectory. (d) circular trajectory localization scenario. (e) S-shaped trajectory localization scenario. (f) spiral trajectory localization scenario.}
\label{fig2}
\end{figure*}
Consider a two-dimensional localization scenario. The receiver's trajectory follows circular, S-shaped, and spiral paths. The emitter is set for near-field and far-field scenarios, with coordinates $[500, -50]^\mathrm{T}\text{m}$ and $[10000, 15000]^\mathrm{T}\text{m}$, respectively. The emitter begins transmitting signal at $t_0=1$ s, with a SRI of $0.01$ s. The detection probability of the receiver is $P_d=0.9$. The total observation duration is set to $5$ s, the emitter transmits a total of $M=400$ pulses during this period. Additionally, the localization results are evaluated using the Root Mean Square Error (RMSE) of the position estimates, defined as RMSE $=\left(\frac{1}{L}\sum_{k=1}^{L}\parallel \hat{\mathbf{u}}_{k}-\mathbf{u}\parallel^{2}\right)^{\frac{1}{2}}$, where $\hat{\mathbf{u}}_{k}$ represents the estimated position of the emitter in the $k$-th Monte Carlo trial, and $L=2000$ Monte Carlo trials are conducted. \\
\begin{figure}[!b]
\centering
\subfloat[]{\includegraphics[width=1.7in]{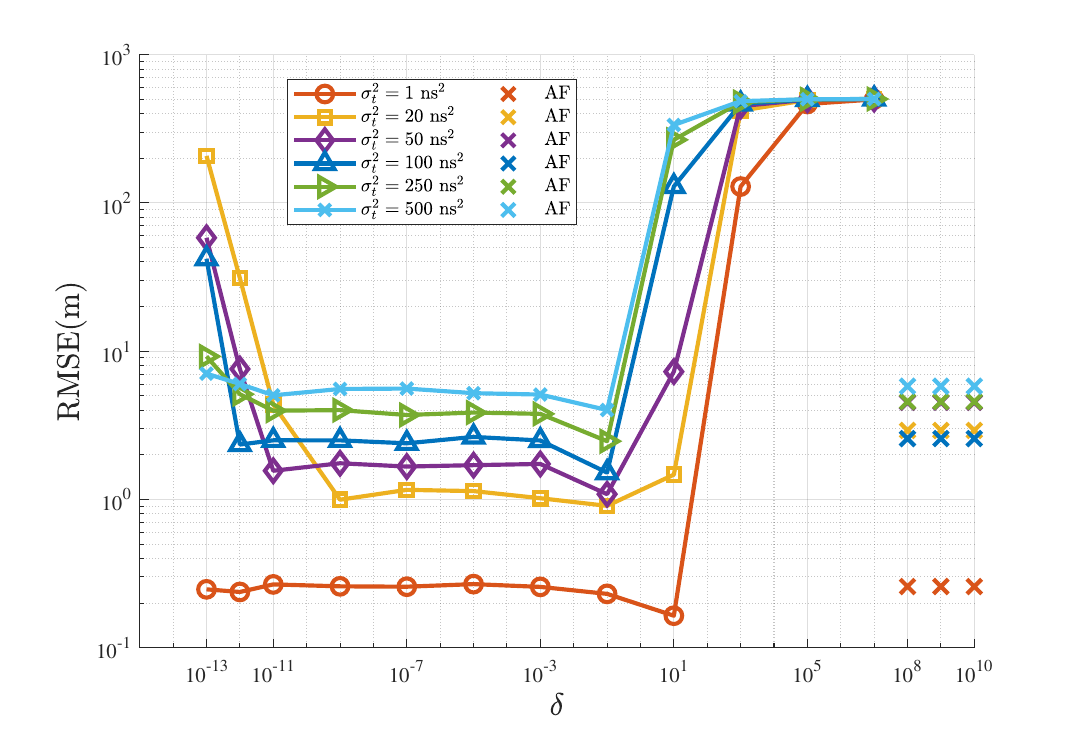}}%
\label{fig1_a}
\subfloat[]{\includegraphics[width=1.7in]{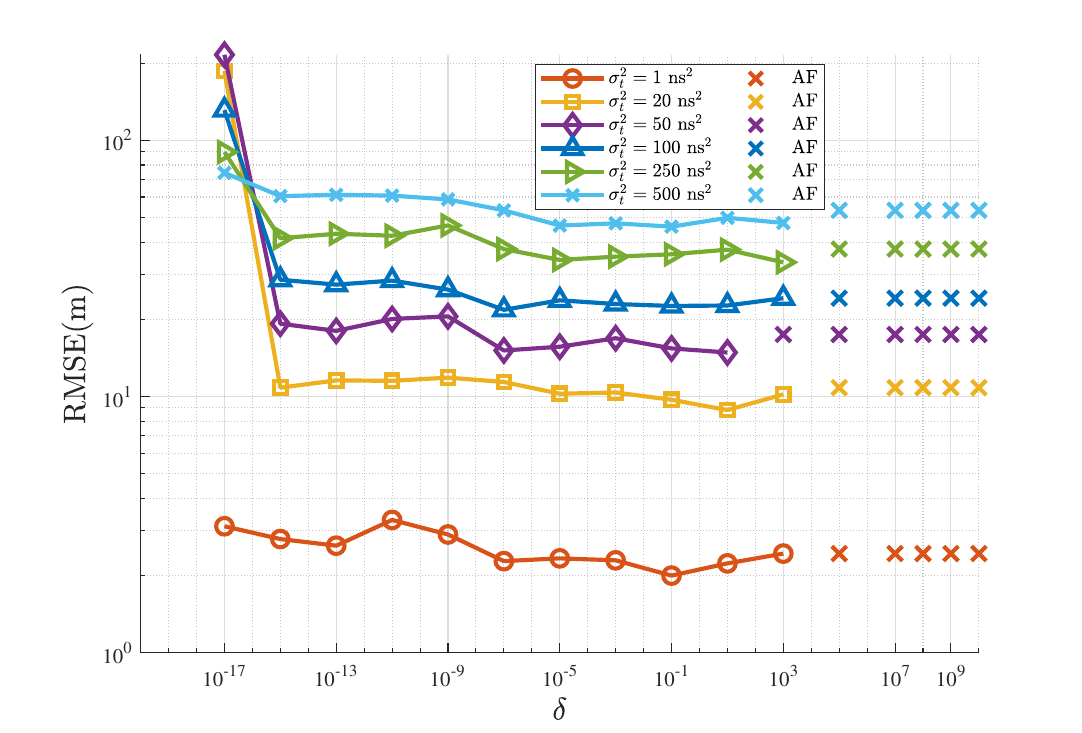}}%
\label{fig1_b}
\caption{Impact of penalty factors on the localization performance of the SOCP algorithm (circular trajectory localization scenario). (a) near-field. (b) far-field.}
\label{fig1}
\end{figure}
\indent In Fig.~\ref{fig2}, the proposed algorithm is compared with several current localization algorithms \cite{ref14, ref15, ref16} under three trajectory conditions, keep the penalty factors of SOCP and SDP consistent. Presented the CRLB graphs corresponding to each trajectory. Compared to other algorithms, the added penalty terms make the relaxed constraints as close as possible to the original constraints, thus improving the localization accuracy of the proposed algorithm in the current scenario. The simulation results show that the proposed algorithm closely approximates the CRLB under both near-field and far-field conditions. This suggests that the added penalty term not only resolves the convex hull issue in \eqref{equ9}, but also improves the performance of the SOCP algorithm for near-field target localization. In contrast, without the penalty term introduced in \eqref{equ10}, the algorithm fails to provide accurate estimates of far-field emitters (NPT stands for no penalty term). We compare the complexity of the algorithms and summarize them in Table \ref{table1}. The SOCP algorithm is less complex than the SDP method, while the complexity of the other two iterative methods depends mainly on initial value selection.\\
\indent In Fig.~\ref{fig1}, the effect of penalty factors on the performance of the SOCP localization algorithm is analyzed under both near-field and far-field conditions. We set $\sigma_t^2=\{1, 20, 50, 100,250,500\}\ \text{ns}^2 $. It can be observed that under varying error conditions, the optimal range for the penalty factor is about $(10^{-10}, 10^0)$. Within this range, the SOCP algorithm achieves accurate target localization. Nevertheless, the algorithm fails when the penalty factor is too large (as indicated by a difference sign) and produces higher localization errors when the factor is too small.
\begin{table}[!h]
\setlength{\tabcolsep}{4pt}
\centering
\label{tab:my-table}

\begin{tabular}{|c|c|c|c|c|}
\hline
Method     & SOCP & SDP & MLE & SDTD \\ \hline
Complexity & $\mathcal{O}(M^{3.5})$   &  $\mathcal{O}(M^{6.5})$   &  $\mathcal{O}(N_{ite}M^{3})$   &   $\mathcal{O}(N_{ite}(4M+8))$   \\ \hline
Time (s)       &   1.37   &   23.95  &   0.42  &   0.32   \\ \hline
\end{tabular}

\caption{Computational complexity and average running time (s) of the algorithms}
\label{table1}
\end{table}
\vspace{-7pt}
\section{Conclusions}
This letter proposes a TOA-based localization algorithm for SRI-unknown stationary emitter with a single-moving receiver. It first establishes a least-squares model for the localization problem, considering the case of missed detection. The model is subsequently transformed into a SOCP optimization problem, where we have defined a new penalty factor to avoid the localization failure for far-field target. Simulation experiments demonstrate that the algorithm effectively locates the target in both far-field and near-field scenarios, with its localization performance approaching the CRLB.

\newpage

\bibliographystyle{IEEEtran}
\bibliography{ref.bib}

@article{ref1,
  title={Time delay estimation for passive sonar signal processing},
  author={Carter, GC},
  journal={IEEE Trans. Acoust., Speech, Signal Process.},
  volume={29},
  number={3},
  pages={463--470},
  year={1981},
  publisher={IEEE}
}

@article{ref2,
  title={Optimal source localization and tracking from passive array measurements},
  author={Weinstein, Ehud},
  journal={IEEE Trans. Acoust., Speech, Signal Process.},
  volume={30},
  number={1},
  pages={69--76},
  year={1982},
  publisher={IEEE}
}

@article{ref3,
  title={Wireless sensor network localization techniques},
  author={Mao, Guoqiang and Fidan, Bar{\i}{\c{s}} and Anderson, Brian DO},
  journal={Comput. Netw.},
  volume={51},
  number={10},
  pages={2529--2553},
  year={2007},
  publisher={Elsevier}
}

@article{ref5,
  title={Exact and approximate solutions of source localization problems},
  author={Beck, Amir and Stoica, Petre and Li, Jian},
  journal={IEEE Trans. Signal Process.},
  volume={56},
  number={5},
  pages={1770--1778},
  year={2008},
  publisher={IEEE}
}

@article{ref6,
  title={Conical localization from angle measurements: An approximate convex solution},
  author={Alamdari, Ehsan and Behnia, Fereidoon and Amiri, Rouhollah},
  journal={IEEE Sensors Lett.},
  volume={6},
  number={5},
  pages={1--4},
  year={2022},
  publisher={IEEE}
}

@article{ref8,
  title={Solution and performance analysis of geolocation by TDOA},
  author={Ho, KC and Chan, YT},
  journal={IEEE Trans. Aerospace Electron. Syst.},
  volume={29},
  number={4},
  pages={1311--1322},
  year={1993},
  publisher={IEEE}
}

@article{ref9,
  title={Multidimensional scaling-based TDOA localization scheme using an auxiliary line},
  author={Jiang, Wuyang and Xu, Changqing and Pei, Ling and Yu, Wenxian},
  journal={IEEE Signal Process. Lett.},
  volume={23},
  number={4},
  pages={546--550},
  year={2016},
  publisher={IEEE}
}

@article{ref10,
  title={Single-sensor RF emitter localization based on multipath exploitation},
  author={O'connor, Alan and Setlur, Pawan and Devroye, Natasha},
  journal={IEEE Trans. Aerospace Electron. Syst.},
  volume={51},
  number={3},
  pages={1635--1651},
  year={2015},
  publisher={IEEE}
}

@article{ref12,
  title={Bearings-only target localization using total least squares},
  author={Do{\u{g}}an{\c{c}}ay, Kutluyil},
  journal={Signal Process.},
  volume={85},
  number={9},
  pages={1695--1710},
  year={2005},
  publisher={Elsevier}
}

@article{ref14,
  title={Source localization using a moving receiver and noisy TOA measurements},
  author={Liu, Yang and Guo, Fucheng and Yang, Le and Jiang, Wenli},
  journal={Signal Process.},
  volume={119},
  pages={185--189},
  year={2016},
  publisher={Elsevier}
}

@article{ref17,
  title={A 1-D search approach for single sensor passive localization based on signal periodicity},
  author={Feng, Xuefeng and Huang, Zhen and He, Jiazhi},
  journal={IEEE Commun. Lett.},
  volume={25},
  number={7},
  pages={2221--2225},
  year={2021},
  publisher={IEEE}
}

@article{ref20,
  title={Efficient convex relaxation methods for robust target localization by a sensor network using time differences of arrivals},
  author={Yang, Kehu and Wang, Gang and Luo, Zhi-Quan},
  journal={IEEE Trans. Signal Process.},
  volume={57},
  number={7},
  pages={2775--2784},
  year={2009},
  publisher={IEEE}
}

@article{ref24,
  title={Modifications of the Euclidean algorithm for isolating periodicities from a sparse set of noisy measurements},
  author={Casey, Stephen D and Sadler, Brian M},
  journal={IEEE Trans. Signal Process.},
  volume={44},
  number={9},
  pages={2260--2272},
  year={1996},
  publisher={IEEE}
}

@inproceedings{ref4,
  title={A simple and efficient iterative method for TOA localization},
  author={Zou, Yanbin and Liu, Huaping},
  booktitle={ICASSP 2020-2020 IEEE international conference on acoustics, speech and signal processing (ICASSP)},
  pages={4881--4884},
  year={2020},
  organization={IEEE}
}

@inproceedings{ref11,
  title={RF transmitter geolocation based on signal periodicity: Concept and implementation},
  author={Quitin, Fran{\c{c}}ois and Madadi, Zahra and Tay, Wee Peng},
  booktitle={2015 IEEE International Conference on Communications (ICC)},
  pages={4593--4598},
  year={2015},
  organization={IEEE}
}

@inproceedings{ref13,
  title={Doppler frequency geolocation of uncooperative radars},
  author={Lee, BH and Chan, YT and Chan, F and Du, Huai-Jing and Dilkes, Fred A},
  booktitle={MILCOM 2007-IEEE Military Communications Conference},
  pages={1--6},
  year={2007},
  organization={IEEE}
}

@inproceedings{ref15,
  title={Emitter source localization using time-of-arrival measurements from single moving receiver},
  author={Zou, Yanbin and Wan, Qun},
  booktitle={2017 IEEE International Conference on Acoustics, Speech and Signal Processing (ICASSP)},
  pages={3444--3448},
  year={2017},
  organization={IEEE}
}

@inproceedings{ref16,
  title={A single sensor passive localization algorithm using second difference of time delay},
  author={Zhang, Shangyu and Huang, Zhen and He, Jiazhi},
  booktitle={2017 IEEE Global Conference on Signal and Information Processing (GlobalSIP)},
  pages={328--332},
  year={2017},
  organization={IEEE}
}

@inproceedings{ref25,
  title={Maximum-likelihood period estimation from sparse, noisy timing data},
  author={McKilliam, Robby and Vaughan, I and Clarkson, L},
  booktitle={2008 IEEE International Conference on Acoustics, Speech and Signal Processing},
  pages={3697--3700},
  year={2008},
  organization={IEEE}
}

@misc{ref26,
  title={Fundamentals of Statistical Signal Processing: Estimation Theory},
  author={Kay, Steven M},
  year={1993},
  publisher={Prentice Hall}
}

@article{add1,
  title={Ziv-Zakai bound for DOAs estimation},
  author={Zhang, Zongyu and Shi, Zhiguo and Gu, Yujie},
  journal={IEEE Trans. Signal Process.},
  volume={71},
  pages={136--149},
  year={2022},
  publisher={IEEE}
}

@article{add2,
  title={Adaptive beamforming for cascaded sparse diversely polarized planar array},
  author={Yue, Yaxing and Zhou, Chengwei and Xing, Fangyuan and Choo, Kim-Kwang Raymond and Shi, Zhiguo},
  journal={IEEE Trans. Veh. Technol.},
  volume={72},
  number={12},
  pages={15648--15664},
  year={2023},
  publisher={IEEE}
}

@article{add3,
  title={Polynomial rooting-based parameter estimation for polarimetric monostatic MIMO radar},
  author={Yue, Yaxing and Wang, Yong and Xing, Fangyuan and Shi, Zhiguo and Liao, Guisheng},
  journal={Signal Process.},
  volume={212},
  pages={109172},
  year={2023},
  publisher={Elsevier}
}

@article{add4,
  title={Single-platform passive emitter localization with bearing and Doppler-shift measurements using pseudolinear estimation techniques},
  author={Nguyen, Ngoc Hung and Do{\u{g}}an{\c{c}}ay, Kutluy{\i}l},
  journal={Signal Process.},
  volume={125},
  pages={336--348},
  year={2016},
  publisher={Elsevier}
}

@article{add5,
  title={Semidefinite programming for unified TDOA-based localization under unknown propagation speed},
  author={Qi, Hengnian and Wu, Xiaoping and Jia, Liangquan},
  journal={IEEE Communications Letters},
  volume={24},
  number={9},
  pages={1971--1975},
  year={2020},
  publisher={IEEE}
}

@ARTICLE{add6,
  author={Yue, Yaxing and Zheng, Hang and Shi, Zhiguo and Liao, Guisheng},
  journal={IEEE Trans. on Vehicular Technology}, 
  title={Two-stage Reconstruction for Co-array 2D DOA Estimation of Mixed Circular and Noncircular Signals}, 
  year={2025},
  volume={},
  number={},
  pages={1-15},
  publisher={IEEE}
}

\end{document}